\documentclass[aps,pra,reprint,superscriptaddress,amsmath,amssymb,longbibliography]{revtex4-2}
\usepackage{amsthm,graphicx}
\usepackage[hidelinks]{hyperref}
\hypersetup{pdftitle={Non-entangling capacity of the thermal-loss channel},
  pdfauthor={Giuseppe Ortolano and Stefano Pirandola}}

\newtheorem{theorem}{Theorem}
\newtheorem{proposition}[theorem]{Proposition}
\newtheorem{corollary}[theorem]{Corollary}
\newtheorem{lemma}[theorem]{Lemma}
\newcommand{\Tr}{\operatorname{Tr}}
\newcommand{\Sep}{\operatorname{SEP}}
\newcommand{\NE}{\mathrm{NE}}
\newcommand{\id}{\mathrm{id}}
\newcommand{\Er}{E_{\mathrm R}}
\newcommand{\chan}{\mathcal L_{\eta,n_e}}
\newcommand{\twin}{\mathcal L_{\eta,N_0}}
\newcommand{\Dt}{D_{\rm th}}
\newcommand{\kb}{K_{\mathrm{priv}}^{\NE}}
\allowdisplaybreaks[2]

\newcommand{\tw}{\mathrm{tw}_{\mu}}

\begin{document}
\title{Non-entangling capacity of the thermal-loss channel}
\author{Giuseppe Ortolano}
\affiliation{Leonardo Innovation Labs -- Quantum Technologies, Via Tiburtina km 12400, 00131 Rome, Italy}
\author{Stefano Pirandola}
\affiliation{Department of Computer Science, University of York, York YO10 5GH, United Kingdom}

\begin{abstract}
We determine the entanglement-distribution and private-state generation capacities of the
memoryless thermal-loss channel under adaptive non-entangling operations. Below the
entanglement-breaking threshold, both capacities equal the relative entropy between the
actual and threshold thermal environments. At or above the threshold, both capacities
vanish. The converse uses no teleportation simulation and applies to any memoryless channel
whose environment family contains an entanglement-breaking member. For thermal loss, thermal
amplification and additive Gaussian noise the resulting rate bound is the PLOB bound, which
the argument therefore recovers for LOCC and extends to non-entangling assistance. The
converse holds at every block length, where it is an explicit Neyman--Pearson value, and it
implies the strong converse. For thermal loss, the photon counter that implements the
Neyman--Pearson test achieves the same rate under non-entangling assistance, and we
determine the exact exponential decay of the optimal squared fidelity above capacity.
Together with known distillers for the other two channels, which are non-entangling as well,
this gives the non-entangling capacities of all three phase-insensitive single-mode Gaussian
channels: in each case they equal the PLOB bound.
\end{abstract}
\maketitle

\section{Introduction}
How much entanglement can two laboratories share through an optical link that both attenuates light and adds thermal photons? Alice can keep one half of an entangled pair and send the other half to Bob. They can repeat the transmission, store earlier outputs, and use classical messages to decide what to do next. Optimizing over all such local protocols gives the two-way quantum capacity $Q_2$, measured in nearly perfect Bell pairs per transmission. A Bell pair consists of two maximally entangled qubits, one in each laboratory. Together with classical communication, one such pair suffices to teleport a qubit~\cite{Pirandola2015}. Establishing the $Q_2$ of quantum channels is central in quantum information theory~\cite{NielsenChuang,Simeone,Serafini,BvL,Weedbrook}.

For an optical link that transmits a fraction $\eta$ of the input power, the distinction between loss and thermal noise matters. In 2009, Ref.~\cite{pirandolaRCI} obtained the achievable rate $\max\{0,-\log_2(1-\eta)-g_2(n_e)\}$ for both entanglement and secret key. Here $n_e$ is the mean number of photons per environment mode and $g_2(x)=(x+1)\log_2(x+1)-x\log_2 x$ is its thermal entropy in bits, with $g_2(0)=0$. For pure loss, $n_e=0$, the PLOB upper bound of Ref.~\cite{plob} matches that rate. With positive thermal noise below the entanglement-breaking threshold, the PLOB upper bound lies strictly above the 2009 lower bound. Improved secret-key rates were obtained with trusted receiver noise and studied under optimized Gaussian measurements in Refs.~\cite{ottaviani,ortolanoGaussian}. For quantum communication, distillation protocols improved the lower bounds in Refs.~\cite{mele,bplower}. The value of $Q_2$ in this noisy regime remains open.

One way to understand the gap is to ask which restriction on Alice and Bob matters. Local operations and classical communication (LOCC) preserve separability. If Alice and Bob start with a mixture of product states, LOCC alone cannot entangle them~\cite{chitambarLOCC}. We keep this restriction and allow any operation that obeys it, including joint operations on the two laboratories. Such operations are called ordinary \emph{non-entangling} (NE) operations~\cite{brandao}. The condition applies to all the registers on which the operation acts, including the parties' memories and classical records.

We find that this larger class attains the thermal-loss PLOB bound for both entanglement distribution and private-state generation. The photon-counting protocol that achieves this rate was obtained in Ref.~\cite{bp} for operations that completely preserve positivity of the
partial transpose (PPT), a standard entanglement test. The final distillation map in that
construction has isotropic output. For such an output, positivity of the partial transpose
implies separability by the criterion of Ref.~\cite{isotropic}. The same protocol therefore
achieves the PLOB rate under ordinary NE assistance. The two classes of operations obey
different constraints, so the PPT converse alone leaves the ordinary NE capacity open.

We prove the matching converse for all adaptive ordinary NE protocols, including protocols
with quantum memories and private-state targets, without teleportation
simulation. The idea is to use the environment parametrization of the channel and to compare
the actual channel with the same channel driven by the thermal environment at the
entanglement-breaking threshold. With that environment the channel breaks entanglement at
every use, the laboratories stay separable throughout, and any test certifying the target
accepts with probability at most $1/K$. Since only the environments differ, the whole
protocol acts as one quantum channel on the $M$ environment inputs, and the target test
becomes a test between two product states of the environment. Reducing an adaptive protocol
to a test on the environments is standard in channel
discrimination~\cite{takeoka,pirandolaLupo}. From there we take the
entanglement-breaking member as the reference to obtain our capacity bound. Neither
teleportation covariance nor an amortized entanglement measure enters. The argument applies
to every memoryless channel whose environment family contains an entanglement-breaking
member, and since the free rounds need only keep separable states separable, it covers LOCC
as well as NE assistance. Our Theorem~\ref{thm:converse} states the resulting capacity bound,
the relative entropy between the two environments. It is not restricted to Gaussian
channels. For qubit Pauli channels, for example, it again gives the PLOB bound.

For thermal loss, thermal amplification and additive Gaussian noise, this comparison gives
the PLOB bound. For LOCC this is a new proof of a known bound; for NE assistance it is the
converse we need, and with the distillers of Ref.~\cite{bp}, which are NE as well, it
determines the NE capacities of all three channels. At finite block length the comparison
gives more than an exponent: the bound is the exact Neyman--Pearson value for the two
environments, available in closed form, and it implies the strong converse. Because the comparison acts on environments
rather than channels, its exponent is an ordinary relative entropy, whereas
Ref.~\cite{christandlMH} bounds two-way private capacities by the max-relative entropy to
entanglement-breaking channels. For all sufficiently large block lengths and every target
dimension $K\geq3$, a randomized photon-counting test attains the finite-block value for
both targets in the limit of high probe energy, over the entire ordinary NE class. For
thermal loss we also determine how fast the optimal squared fidelity
decays at every rate above capacity.

Achievability rests on the same two environments. Both are diagonal in the Fock basis,
and their likelihood ratio decreases with the total photon number, so the Neyman--Pearson
test between them is a threshold on the total count~\cite{neymanPearson}. On the channel
output this count is carried by the input mode of a virtual amplifier that undoes the
attenuation, and can be read with the standard SU(1,1) readout~\cite{yurkeSU11,cavesSU11}.
In isotropic test-and-prepare form, the threshold on this noise mode is the completely
PPT-preserving distiller of Ref.~\cite{bp}. The separable photon-count bound below makes it
non-entangling.

We prove this separable photon-count bound directly on the separable set. The proof uses
neither the partial transpose nor Gaussianity, allows arbitrary local ancillas, and shows
where separability enters: a separable state cannot look quieter than the spontaneous
emission of the virtual amplifier~\cite{caves1982}. The bound, and the fixed-gain achievable
rate built on it, also follow from the partial-transpose identity and photon-threshold tests
of Ref.~\cite{bp}. Besides the NE property of the threshold test, the bound gives a
distillation guarantee from one measured mean and a single-block witness for the relative
entropy of entanglement (REE) of arbitrary states. Refs.~\cite{pirenergy,bp} give the
high-energy REE limits for thermal-loss probe states. Here we establish
strict nonattainment for every normal probe whenever the capacity is positive.

Every LOCC protocol preserves separability between transmissions~\cite{chitambarLOCC}. Our result therefore gives
\begin{equation}
  Q_2(\chan)\leq E_{\NE}(\chan)=\Phi_\eta(n_e),
\end{equation}
where $\Phi_\eta(n_e)$ is the thermal-loss PLOB bound.
For positive noise below the entanglement-breaking threshold, this equality determines the
rate attainable in the larger NE class. Any improvement on the upper bound for $Q_2$ in this
regime must use a restriction of LOCC beyond preservation of separability.

\section{Model and capacities}
For $x\geq0$ write $\tau_x=\sum_{j\geq0}p_x(j)|j\rangle\langle j|$ for a single-mode thermal
state of mean photon number $x$, where
\begin{equation}
 p_x(j)=\frac{1}{1+x}\left(\frac{x}{1+x}\right)^j .
 \label{eq:geom}
\end{equation}
Its entropy is $h(x)=(x+1)\ln(x+1)-x\ln x$~\cite{holevoWerner}. We take $p_0$ to be the vacuum law and
$0\ln0=0$. For ease of notation, rates and entropies are in nats from here on, and numerical
values are given in bits, as stated where they appear. The thermal-loss channel of transmissivity $0<\eta<1$ acts in the Heisenberg picture
as
\begin{equation}
 b=\sqrt{\eta}\,a'+\sqrt{1-\eta}\,e,~~ e\text{ in }\tau_{n_e}.
 \label{eq:beamsplitter}
\end{equation}
Environments are independent between uses. By the criterion in Refs.~\cite{holevo,plob},
the channel is entanglement breaking (EB) precisely when $n_e\geq N_0:=\eta/(1-\eta)$. Below
this threshold the PLOB value is an ordinary thermal relative entropy,
\begin{align}
 \Phi_\eta(n_e)&=\Dt(n_e\|N_0) \nonumber\\[-2pt]
 &=-\ln(1-\eta)-n_e\ln\eta-h(n_e),\label{eq:plob}\\
 \Dt(x\|y)&=\ln\frac{1+y}{1+x}+x\ln\frac{x(1+y)}{y(1+x)}.
 \label{eq:thermD}
\end{align}
Here $\Dt(x\|y):=D(\tau_x\|\tau_y)$ for $y>0$. Indeed $p_{N_0}(j)=(1-\eta)\eta^j$. We set
$\Phi_\eta(n_e)=0$ in the EB region. Equation~\eqref{eq:thermD} at $x=0$ is understood by
continuity.

For bipartite systems on separable Hilbert spaces, $\Sep(A:B)$ denotes the trace-norm closed
convex hull of product states~\cite{holevoShirokovWerner}. A state is normal if it is given
by a density operator, and a quantum channel acts on such states. A quantum channel $\Lambda$
between two laboratory cuts is NE if it takes separable inputs to separable outputs, and the
actual map acting on all held registers must have this property. Note that one may not regard
$\Lambda\otimes\id$ as free solely because $\Lambda$ is NE. We use the extended quantum
relative entropy $D$ and the relative entropy of entanglement
$\Er(\rho)=\inf_{\sigma\in\Sep} D(\rho\|\sigma)$ as defined in Refs.~\cite{lindblad,vedral,vedralQuantifying}.

An $M$-use protocol starts from a separable state. In round $i$ the parties apply an NE
channel to their registers, leaving a signal $A'_i$ on Alice's side. The channel sends
$A'_i$ to Bob and updates the cut from $R_A A'_i:R_B$ to $R_A:R_B B'_i$. A final NE map
produces the target registers. Local classical records and any records accessible for
feed-forward belong to these registers. We impose no input-energy constraint.

For $K\geq1$ let $\Psi_K=|\psi_K\rangle\langle\psi_K|$ with
$|\psi_K\rangle=K^{-1/2}\sum_{j=1}^K|j,j\rangle$. We use squared fidelity
$F(\rho,\gamma)=\|\sqrt{\rho}\sqrt{\gamma}\|_1^2$. Entanglement distribution has target
$\Psi_K$. Private-state generation has target
\begin{equation}
 \gamma_K=V(\Psi_K\otimes\rho_{\rm sh})V^\dagger ,
 \label{eq:priv}
\end{equation}
where $\rho_{\rm sh}$ is a state of the bipartite shield and $V$ is a twisting unitary controlled
by the key registers, as in Ref.~\cite{private}. The target may depend on the code. Denote
the respective capacities by $E_{\NE}$ and $\kb$. A rate is achievable if
$\liminf_{M\to\infty}M^{-1}\ln K_M$ is at least that rate and the unconditional squared
fidelity tends to one. The privacy task in this definition concerns the retained bipartite
state. A formulation using classical secret randomness must additionally fix Eve's access to
the implementation of the global free maps. For example, a trusted NE replacement channel
could itself supply a correlated classical register whose value is hidden from Eve.

With this notation in place, we can state the first main result of the paper.
\begin{theorem}[Ordinary NE capacities]\label{thm:capacity}
For the memoryless thermal-loss channel,
\begin{equation}
 E_{\NE}(\chan)=\kb(\chan)=\Phi_\eta(n_e).
 \label{eq:cap}
\end{equation}
If $\liminf M^{-1}\ln K_M>\Phi_\eta(n_e)$, the squared fidelity of either task tends to zero.
\end{theorem}
Section~\ref{sec:converse} proves the converse for a general class of channels.
Section~\ref{sec:distill} gives the achievable rates, identifies the finite-block regimes in
which the converse is attained as a supremum, and determines how fast the optimal fidelity
decays above capacity. Section~\ref{sec:ree} treats the REE of the channel and of
finite-energy probes, and Section~\ref{sec:pi} extends the capacities to thermal
amplification and additive Gaussian noise.

\section{A converse by environment comparison}\label{sec:converse}
The converse rests on a single comparison that does not use the details of thermal
loss. Consider a family of channels
\begin{equation}
 \mathcal N_\theta(X)=\Tr_{E'}[U(X\otimes\theta)U^\dagger]
 \label{eq:envfamily}
\end{equation}
with a fixed interaction $U$, so that the parameter is carried only by the environment state
$\theta$~\cite{takeoka}, and let $\theta_0$ be a member for which $\mathcal N_{\theta_0}$ is
entanglement breaking. For a classical environment, take a fixed measurable family of
channels $\mathcal N_x$ and average $\mathcal N_x(X)$ against the law $\theta(dx)$.
For thermal loss, $U$ is the beam splitter of Eq.~\eqref{eq:beamsplitter},
$\theta=\tau_{n_e}$, and the natural reference is $\theta_0=\tau_{N_0}$, the least noisy
thermal environment that breaks entanglement. We call the channel with environment
$\tau_{N_0}$ the EB twin and denote it by $\twin$.

If every transmission is replaced by
$\mathcal N_{\theta_0}$, nothing the parties do can create entanglement, so the final state
is separable and passes any target test with probability at most $1/K$. The replacement
changes only the environment inputs, so the protocol cannot tell the two runs apart better
than an optimal test on the environments can. We measure this with the hypothesis-testing
relative entropy~\cite{wangRenner}. For density operators $P,Q$ and $0\leq\varepsilon<1$,
\begin{equation}
 \begin{aligned}
 \beta_{1-\varepsilon}(P,Q)&=
 \inf_{\substack{0\leq T\leq I\\
              \operatorname{Tr}(TP)\geq1-\varepsilon}}
              \operatorname{Tr}(TQ),\\
 D_H^\varepsilon(P\|Q)&=-\ln\beta_{1-\varepsilon}(P,Q).
 \end{aligned}
 \label{eq:testing-definition}
\end{equation}

\begin{lemma}[Environment comparison]\label{lem:env}
Let an $M$-use adaptive ordinary NE protocol over $\mathcal N_\theta$ have target-test
acceptance $a_M$, for either target of Schmidt rank or key dimension $K$, with the target
tests $\Pi$ of Appendix~\ref{app:testing}. Then
\begin{equation}
 a_M\leq\sup\bigl\{\operatorname{Tr}(T\theta^{\otimes M}):0\leq T\leq I,\
 \operatorname{Tr}(T\theta_0^{\otimes M})\leq 1/K\bigr\}.
 \label{eq:env}
\end{equation}
In particular, $a_M\geq1-\varepsilon$ implies
$\ln K\leq D_H^\varepsilon(\theta^{\otimes M}\|\theta_0^{\otimes M})$.
For classical environments the tests are measurable functions with values in $[0,1]$
and the traces are expectations under the respective product laws.
\end{lemma}
\begin{proof}
Fix the protocol, including its rules for conditioning later operations on earlier outcomes.
Prepare the $M$ environments at the start and feed the $i$th one into $U$ at use $i$. The
protocol, including its interleaved maps and initial separable state, is then a single
completely positive trace-preserving map $\mathcal P_M$ from the environment inputs to its
final registers, independent of $\theta$. The operator $T=\mathcal P_M^*(\Pi)$ has
acceptance $a_M$ on $\theta^{\otimes M}$. On $\theta_0^{\otimes M}$ every use implements the
entanglement-breaking channel, since the unused environments remain in product with the
laboratories. On a product input $\rho_{R_A A'}\otimes\sigma_{R_B}$ the channel produces a
separable state on $R_A:B'$ tensored with $\sigma_{R_B}$. Convexity and trace-norm
continuity then give separability across $R_A:R_B B'$ for every input separable across
$R_A A':R_B$. Induction through the NE rounds gives a separable final state, which passes
$\Pi$ with probability at most $1/K$.

For a classical environment let $g(x_1,\ldots,x_M)$ be the acceptance probability when
use $i$ implements $\mathcal N_{x_i}$. Its expectation under $\theta^{\otimes M}$ is $a_M$.
Averaging under $\theta_0^{\otimes M}$ implements the EB channel at each use, so the same
induction bounds this expectation by $1/K$.
\end{proof}

Dividing by the number of uses turns the lemma into a capacity bound.
\begin{theorem}[Converse by environment comparison]\label{thm:converse}
Let $\mathcal N_{\theta_0}$ be entanglement breaking for some environment state $\theta_0$.
For the memoryless channel $\mathcal N_\theta$ under adaptive ordinary NE assistance,
\begin{equation}
 E_{\NE}(\mathcal N_\theta)
 \leq \kb(\mathcal N_\theta)
 \leq D(\theta\|\theta_0),
 \label{eq:general-converse}
\end{equation}
where $D$ is the relative entropy between the two environments. The same bound holds under
adaptive LOCC assistance.
\end{theorem}
\begin{proof}
The first inequality follows because a maximally entangled state is a private state with a trivial shield. Assume $D(\theta\|\theta_0)<\infty$, since otherwise there is nothing to prove. The effect
$T$ of Lemma~\ref{lem:env} accepts $\theta^{\otimes M}$ with probability $a_M$ and
$\theta_0^{\otimes M}$ with some probability $q\leq1/K_M$. Let $h_2$ be the binary entropy
in nats. The relative entropy of the two binary outcome distributions is
\[
 \begin{aligned}
 &-h_2(a_M)-a_M\ln q-(1-a_M)\ln(1-q)\\
 &\hspace{12mm}\geq a_M\ln K_M-h_2(a_M),
 \end{aligned}
\]
with boundary values taken by continuity. Data processing under $T$ and additivity of the
relative entropy give
\begin{equation}
 a_M\ln K_M-h_2(a_M)\leq M D(\theta\|\theta_0).
 \label{eq:general-weak}
\end{equation}
The target test accepts with probability at least the squared fidelity
(Appendix~\ref{app:testing}), so for a protocol achieving a rate $R$ we have $a_M\to1$.
Dividing by $M$ and taking $M\to\infty$ gives $R\leq D(\theta\|\theta_0)$ for either target.
LOCC maps are NE, so the bound covers adaptive LOCC protocols.
\end{proof}

The proof of the lemma needs no teleportation covariance of
$\mathcal N_\theta$ and no amortized entanglement measure, i.e., the whole protocol is pulled back
to one test on the $M$ environments. The proof uses only that the free rounds keep separable
states separable, so Lemma~\ref{lem:env} holds verbatim for adaptive LOCC and for separable
operations. For the Bell target it also holds for PPT-preserving rounds, with PPT in place
of separable, since a measure-and-prepare channel keeps PPT states PPT and a PPT state has
overlap at most $1/K$ with $\Psi_K$~\cite{rains}. It does not hold for the private target,
since PPT states can be close to private states.

\paragraph{Choice of the environment.}
Theorem~\ref{thm:converse} is useful when $D(\theta\|\theta_0)$ is finite, and it can be
minimized over all entanglement-breaking members of the family. A qubit Pauli channel has a
classical environment, the law $(p_0,\ldots,p_3)$ of the Pauli error. It is entanglement
breaking precisely when no probability exceeds $1/2$. If $1/2<p_0<1$, the best reference lowers $p_0$
to $1/2$ and rescales the other three probabilities to total weight $1/2$. The bound is then
$\ln2-h_2(p_0)$, the PLOB bound for this channel~\cite{plob}.

The description of the environment also matters. Take a qubit erasure channel with erasure
probability $p<1$. If the environment decides only whether to erase, the sole
entanglement-breaking member erases with certainty, and the relative entropy is infinite.
Suppose instead that the environment may also apply a phase flip when it does not erase. The actual
channel never does so. The reference erases with the same probability $p$ and otherwise
flips the phase with probability $1/2$, which dephases the qubit completely. The bound
becomes $(1-p)\ln2$, the two-way capacity of the erasure channel~\cite{plob}. The theorem is
therefore general, while its tightness depends on the channel and on the chosen environment.

For thermal loss both environment laws are geometric, and the bound reduces to a classical
test on the total photon count. Let $Z_{M,x}$ be the sum of $M$ independent counts with law $p_x$. For
$0\leq n_e<N_0$ define
\begin{equation}
 P^\star_{M,K}=
 \sup_{\substack{0\leq g(k)\leq 1\\\mathbb E\,g(Z_{M,N_0})\leq 1/K}}
              \mathbb E\,g(Z_{M,n_e}).
 \label{eq:power}
\end{equation}
\begin{proposition}[Finite-block converse for thermal loss]\label{prop:finite}
Every adaptive ordinary NE protocol for either target has squared fidelity at most
$P^\star_{M,K}$. In the EB region it has squared fidelity at most $1/K$.
\end{proposition}
\begin{proof}
Apply Lemma~\ref{lem:env} with $\theta=\tau_{n_e}$ and $\theta_0=\tau_{N_0}$. The target
test accepts with probability at least the squared fidelity (Appendix~\ref{app:testing}).
Both environment states are diagonal in the Fock basis, so only the diagonal entries of the
pulled-back test matter. Within each total-number sector the number strings are
equiprobable for both positive means, so averaging the diagonal test entries in each sector
gives a single function $g(k)$. The same averaging works when the true environment is
vacuum. This proves~\eqref{eq:power}. In the EB case the actual output is separable.
\end{proof}
Appendix~\ref{app:testing} evaluates $P^\star_{M,K}$ in closed form as a Neyman--Pearson
value for two negative-binomial laws and proves the strong converse stated in
Theorem~\ref{thm:capacity}. Section~\ref{sec:pi} applies Lemma~\ref{lem:env} to thermal
amplification and additive Gaussian noise, where the exponents are again the PLOB
bounds~\cite{plob}.

\section{The photon-threshold protocol}\label{sec:distill}
\subsection{The noise mode}
Alice prepares a two-mode squeezed vacuum (TMSV) of modes $a,a'$ and transmits $a'$. Let
$\mu=\cosh 2\xi$ be the quadrature variance in units of the vacuum variance, so the input
mean per mode is $N=(\mu-1)/2$. Denote the state of $a,b$ after the channel by $\rho_\mu$.
For the output modes introduce the inverse two-mode squeezer $W=\exp[r(ab-a^\dagger
b^\dagger)]$~\cite{schumakerCaves} and the modes
\begin{equation}
 \begin{aligned}
 c&=W^\dagger b W=\cosh r\,b-\sinh r\,a^\dagger,\\
 d&=W^\dagger a W=\cosh r\,a-\sinh r\,b^\dagger .
 \end{aligned}
 \label{eq:modes}
\end{equation}
These canonical modes are the two inputs to a virtual amplifier of gain $G=\cosh^2r$ whose
outputs are $a,b$. Undoing an amplifier and counting the photons of its input is the
standard SU(1,1) readout~\cite{yurkeSU11,cavesSU11}; Ref.~\cite{takeoka} uses it with TMSV
probes to estimate the excess noise of thermal channels. We choose the phase convention $\langle aa'\rangle>0$. At
$G=(1-\eta)^{-1}=1+N_0$, the combination in~\eqref{eq:modes} cancels the attenuation
exactly,
\begin{equation}
 c=e+\sqrt{N_0}\,(a'-a^\dagger).
 \label{eq:noise}
\end{equation}
The second term contains the Einstein--Podolsky--Rosen (EPR) combination of the probe modes.
For independent vacuum inputs $\alpha,\alpha'$, one has
$a'-a^\dagger=e^{-\xi}(\alpha'-\alpha^\dagger)$. Thus $c$ is a centered Gaussian mode with
$\langle cc\rangle=0$ and thermal photon statistics of mean
\begin{equation}
 n_\mu=n_e+N_0 e^{-2\xi}
      =n_e+\frac{N_0}{\mu+\sqrt{\mu^2-1}} .
 \label{eq:noise-mean}
\end{equation}
For the EB twin the finite-energy mean is $N_0+N_0e^{-2\xi}$. At high energy the two laws
approach $p_{n_e}$ and $p_{N_0}$, respectively. This is convergence of a measured mode in a
sequence of physical states and requires no infinite-energy density operator. Equations (O7)
and (O8) of Ref.~\cite{bp}, evaluated at the gain above, give~\eqref{eq:noise-mean} and the
associated finite-energy rate.

\subsection{A direct separability proof and rates for general inputs}
For $M$ pairs put $\hat N_c=\sum_{i=1}^M c_i^\dagger c_i$. In the following lemma the gain
can be arbitrary, so $N_0$ denotes $\sinh^2r$. In all channel applications we use the
matched gain of Eq.~\eqref{eq:noise}.
\begin{lemma}[Separable generating function]\label{lem:floor}
For $0\leq s\leq1$ and any state separable between the laboratories, including arbitrary
local ancillary modes,
\begin{equation}
 \Tr[\sigma s^{\hat N_c}]\ \leq\ G_0(s)^M,~~
 G_0(s)=\frac{1}{1+(1-s)N_0}.
 \label{eq:floor}
\end{equation}
The product vacuum attains equality.
\end{lemma}
This inequality follows from the stronger operator identity in Eq.~(C3) of Ref.~\cite{bp}.
Indeed, for $A(s)=s^{c^\dagger c}$ that identity yields $\|A(s)^\Gamma\|_\infty=G_0(s)$,
where $\Gamma$ is partial transpose on Bob. Tensor products and positivity of
$\sigma^\Gamma$ establish the bound for PPT states as well. Appendix~\ref{app:floor} gives a
direct proof on the separable set that uses neither partial transposition nor Gaussianity.
It counts the photons of the input mode of the virtual amplifier, as in the SU(1,1)
readout~\cite{yurkeSU11,cavesSU11}, and shows that a separable state cannot look quieter than
the spontaneous emission $N_0=G-1$ of that amplifier~\cite{caves1982}. The mean bound $\langle\hat N_c\rangle\geq MN_0$ follows by taking
$s\uparrow1$ and recovers the corresponding EPR separability criterion of Ref.~\cite{duan}.

For $N_0>0$ set
\begin{equation}
 D_-(x\|N_0)=
 \begin{cases}
 \Dt(x\|N_0),&0\leq x\leq N_0,\\[1pt]
 0,&x>N_0 .
 \end{cases}
 \label{eq:ratefunction}
\end{equation}
Write $T_t=\mathbf{1}_{\{\hat N_c\leq t\}}$. This applies the threshold of the environment test in
Proposition~\ref{prop:finite} to the noise modes. At fixed $M$ the acceptance probabilities
converge to those of the environment test as $\mu\to\infty$. The likelihood ratio of the actual
and threshold environments decreases with the total photon number, so the optimal test
accepts below a threshold~\cite{neymanPearson}. Placing $T_t$ in the isotropic standard
form, whose exact NE condition is given in Refs.~\cite{rains,brandaoDatta,regulaOneShot},
gives the distiller
\begin{equation}
 \Lambda_{t,K}(\rho)=\Tr(\rho T_t)\Psi_K+
                 \Tr[\rho(I-T_t)]\,\frac{I-\Psi_K}{K^2-1}.
 \label{eq:counter}
\end{equation}
It coincides with the completely PPT-preserving distiller of Ref.~\cite{bp}.
By Ref.~\cite{isotropic}, an isotropic state is separable exactly when its overlap with
$\Psi_K$ is at most $1/K$. By the generating-function bound, for $0\leq t/M\leq N_0$,
\begin{equation}
 \begin{aligned}
 \sup_{\sigma\in\Sep}\Tr(\sigma T_t)
 &\leq \inf_{0<s\leq1}s^{-t}G_0(s)^M\\
 &=\exp[-M\Dt(t/M\|N_0)] .
 \end{aligned}
 \label{eq:chernoff}
\end{equation}
Thus $\Lambda_{t,K}$ is exactly NE for $2\leq K\leq\exp[M\Dt(t/M\|N_0)]$. The classical
record of the test is discarded. Were a success flag locally readable, a product-vacuum
input would give an entangled conditional output with positive probability.

Let $E_D^{\NE}(\rho)$ denote the distillable entanglement of a state under one ordinary NE
map per block of independent copies, with vanishing error. If a two-mode state has finite
$x=\Tr(\rho c^\dagger c)<N_0$, choose $0<\delta<N_0-x$ and set
\[
 t_M=\lfloor M(x+\delta)\rfloor,~~
 K_M=\left\lfloor\exp[M\Dt(t_M/M\|N_0)]\right\rfloor .
\]
The threshold is passed with probability tending to one by the weak law, and the map is NE
for all sufficiently large $M$. Taking $\delta\downarrow0$ proves
\begin{equation}
 E_D^{\NE}(\rho)\geq D_-(x\|N_0).
 \label{eq:staterate}
\end{equation}
No Gaussian assumption on $\rho$ enters this bound. For an arbitrary, possibly correlated
$M$-pair state $\zeta$ with finite $\bar n_c=M^{-1}\Tr(\zeta\hat N_c)$, the same observable
gives the single-block REE witness
\begin{equation}
 \Er(\zeta)\geq M D_-(\bar n_c\|N_0).
 \label{eq:momentree}
\end{equation}
Appendix~\ref{app:witness} proves this statement and the optimization in
Eq.~\eqref{eq:chernoff}. The corresponding tensor-product Rains witness appears in
Appendix~E of Ref.~\cite{bp}.

\paragraph{Proof of achievability in Theorem~\ref{thm:capacity}.}
The parties can prepare $\rho_\mu^{\otimes M}$ using $M$ transmissions and local memories.
For every rate below $\Phi_\eta(n_e)$ with $n_e<N_0$, fix a finite $\mu$ and a positive
margin so the rate from Eq.~\eqref{eq:staterate} exceeds the target, using $n_\mu\downarrow
n_e$. Then take $M\to\infty$. The output approximates $\Psi_{K_M}$, itself a private state
with trivial shield. The rate coincides with the PPT-assisted rate of Ref.~\cite{bp}, here
under ordinary NE assistance and for both tasks.
Proposition~\ref{prop:finite} and Appendix~\ref{app:testing} complete the proof including
the EB region. \hfill$\square$

\subsection{Optimal finite-block fidelity}\label{sec:finite}
Let $F^{\rm ent}_{M,K}$ be the supremum of the squared singlet fidelity of an $M$-use NE
protocol and $F^{\rm priv}_{M,K}$ the corresponding supremum for private targets of key
dimension $K$. These quantities include a supremum over all allowed probe energies. Set
$B_x(t)=\Pr(Z_{M,x}\leq t)$, $B_x(-1)=0$, and $b_x(t)=\Pr(Z_{M,x}=t)$, with $M$ fixed.
\begin{corollary}[Optimal finite-block fidelity in the sharp threshold range]\label{cor:matching}
Suppose $K\geq2$ and $0<n_e<N_0$. Choose the least $t\geq0$ with $B_{N_0}(t)\geq 1/K$ and put
\[
 w=\frac{K^{-1}-B_{N_0}(t-1)}{b_{N_0}(t)}.
\]
If $t\leq (M-1)N_0$ or $t\leq 1$, then
\begin{equation}
 F^{\rm ent}_{M,K}=F^{\rm priv}_{M,K}
 =P^\star_{M,K}=B_{n_e}(t-1)+w\,b_{n_e}(t).
 \label{eq:match}
\end{equation}
For $n_e=0$ and all $M,K$, the common value is $\min\{1,(1+N_0)^M/K\}$.
\end{corollary}
\begin{proof}
Equation~\eqref{eq:testing-definition} fixes the acceptance under the true bath and minimizes
it under the threshold bath. Here $K$ fixes the latter budget at $1/K$, and we maximize
acceptance under the true bath. The likelihood ratio decreases with the total count, so low
counts give the greatest gain in true acceptance per unit of this budget. The
Neyman--Pearson test~\cite{neymanPearson} at false-positive budget $1/K$ accepts for $k<t$ and accepts with
probability $w$ for $k=t$. Accepting all $k<t$ uses $B_{N_0}(t-1)$ of the budget, and the
remainder divided by $b_{N_0}(t)$ gives the boundary weight. The choice of $t$ ensures
$0<w\leq1$. Proposition~\ref{prop:finite} then gives the right-hand side of
Eq.~\eqref{eq:match} as an upper bound. For
the lower bound use the same randomization in Eq.~\eqref{eq:counter}, replacing $T_t$ by
$S=(1-w)T_{t-1}+wT_t$, with $T_{-1}=0$. Calibrating $S$ on the threshold bath determines $w$.
To use $S$ in an NE distiller, we must bound its acceptance on every separable input. Under
the stated conditions Propositions D.2 and D.4 of Ref.~\cite{bp} give
$\|S^\Gamma\|_\infty\leq1/K$. For a product state $\sigma$, $\sigma^\Gamma$ is a density
operator, so
\[
 \Tr(\sigma S)=\Tr(\sigma^\Gamma S^\Gamma)
 \leq\|S^\Gamma\|_\infty\leq 1/K .
\]
Convexity and trace-norm continuity extend the inequality to every separable $\sigma$. The
norm bound is the one used for the completely PPT-preserving distiller in Ref.~\cite{bp}. The
unflagged output is isotropic with overlap at most $1/K$, hence separable, so the distiller is NE.
With the fixed gain $1+N_0$, Eq.~\eqref{eq:noise-mean} makes the true acceptance
$B_{n_\mu}(t-1)+w b_{n_\mu}(t)$. For fixed $M,K$ it tends to the right-hand side of
Eq.~\eqref{eq:match}. The Bell target gives the same lower bound for the private task. For a
vacuum bath, one optimal test is $\min\{1,(1+N_0)^M/K\}T_0$ since $b_{N_0}(0)=(1+N_0)^{-M}$.
Lemma~\ref{lem:floor} proves NE directly in this case.
\end{proof}
Proposition D.4 of Ref.~\cite{bp} establishes optimality within the family of total-number
tests. The channel converse here proves optimality over arbitrary adaptive NE protocols in
the stated range. Outside this range Eq.~\eqref{eq:power} remains an upper bound. For fixed
$K,M$ in the EB region, the optimal fidelity for either task is $1/K$, obtained using a
product state and a Bell target.

\paragraph{A cutoff that requires randomization.}
Take $M=2$, $K=3$, $\eta=1/2$ and $n_e=1/5$, so $N_0=1$.
For the threshold bath Eq.~\eqref{eq:testing-nb} gives $b_1(0)=b_1(1)=1/4$.
Accepting zero photons gives a false-positive probability of $1/4$.
The remaining budget is $1/3-1/4=1/12$, so we accept a one-photon event with
probability $w=(1/12)/(1/4)=1/3$. For the true bath,
$b_{1/5}(0)=25/36$ and $b_{1/5}(1)=25/108$.
The cutoff $t=1$ is in the range of the corollary, giving the
squared-fidelity supremum for either target,
\[
 F^{\rm ent}_{2,3}=F^{\rm priv}_{2,3}
 =\frac{25}{36}+\frac{1}{3}\cdot\frac{25}{108}=\frac{125}{162}.
\]

\paragraph{Large blocks.}
For fixed $\eta$, Corollary~\ref{cor:matching} applies to every $K\geq3$ once $M$ is
sufficiently large. Indeed, $Z_{M,N_0}$ has mean $MN_0$ and variance $MN_0(1+N_0)$,
so the central limit theorem gives
\[
 B_{N_0}(\lfloor(M-1)N_0\rfloor)\longrightarrow 1/2 .
\]
Eventually this probability exceeds $1/3$, so the least threshold for every such $K$
satisfies $t\leq(M-1)N_0$.

\paragraph{Fidelity above capacity.}
Write $F_{M,K}$ for either of the two optimal squared fidelities.
Let $M^{-1}\ln K_M\to R>\Phi_\eta(n_e)$ and put $C_0=\ln(1+N_0)$, the pure-loss
capacity in nats. For $0\leq n_e<N_0$ we have
\begin{equation}
 \lim_{M\to\infty}-\frac{\ln F_{M,K_M}}{M}
 =\begin{cases}
 \Dt(z_R\|n_e), & R<C_0,\\[2pt]
 R-\ln\frac{1+N_0}{1+n_e}, & R\geq C_0 .
 \end{cases}
 \label{eq:fidelity-exponent}
\end{equation}
In the first case $z_R$ is the unique mean in $(0,n_e)$ for which
$\Phi_\eta(z_R)=R$. Thus the decay rate is the cost, under the actual bath, of a
downward fluctuation to the noise level at which the capacity equals $R$.
For pure loss only the second case occurs. In the EB region the exponent is $R$.

To prove this, first take $R<C_0$ and put $k=\lfloor Mz_R\rfloor$. For $x>z_R$,
Stirling's formula in Eq.~\eqref{eq:testing-nb} gives
\[
 b_x(k)=\exp[-M\Dt(z_R\|x)+o(M)] .
\]
For large $M$ the masses increase up to $k$, so
$b_x(k)\leq B_x(k)\leq(k+1)b_x(k)$ gives the same exponent for $B_x(k)$.
Splitting the environment test at $k$ and using the decreasing likelihood ratio gives
\[
 F_{M,K_M}\leq B_{n_e}(k)+\frac{b_{n_e}(k)}{K_M b_{N_0}(k)} .
\]
Both terms have exponent $\Dt(z_R\|n_e)$ since $\Dt(z_R\|N_0)=R$.
Conversely, use the effect $v_M T_k$ in Eq.~\eqref{eq:counter}, where
\[
 v_M=\min\{1,\exp[M\Dt(k/M\|N_0)]/K_M\}.
\]
By Lemma~\ref{lem:floor}, through Eq.~\eqref{eq:chernoff}, a separable input passes
$v_M T_k$ with probability at most $1/K_M$, so the map is NE exactly as $\Lambda_{t,K}$ is.
Since $k/M\to z_R$, we have
$M^{-1}\ln v_M\to0$. Taking the probe-energy supremum at fixed $M$ gives
$F_{M,K_M}\geq v_M B_{n_e}(k)$, proving the first case.
For $R\geq C_0$ the likelihood ratio is largest at the vacuum, giving the upper
bound below. The effect $\min\{1,e^{MC_0}/K_M\}T_0$ gives the lower bound,
\[
 \frac{\min\{1,e^{MC_0}/K_M\}}{(1+n_e)^M}
 \leq F_{M,K_M}\leq\frac{e^{MC_0}}{K_M(1+n_e)^M}.
\]
The exponents agree also at $R=C_0$.

\section{Relative entropy of entanglement}\label{sec:ree}
The capacity does not need the REE, but the environment comparison also controls it.
Applied to one transmission at a time, the comparison bounds how much REE a single use can
create. This is an amortized statement. It gives a quick weak converse and, below, the REE
of the channel. At the threshold the twin has a heterodyne
measure-and-prepare realization,
\begin{equation}
 \twin(X)=\int_{\mathbb C}\frac{d^2z}{\pi}\,
          \langle z|X|z\rangle\,|\sqrt{\eta}\,z\rangle\langle\sqrt{\eta}\,z|.
 \label{eq:heterodyne}
\end{equation}
For a coherent input $|\alpha\rangle$, both sides give a thermal state with displacement
$\sqrt{\eta}\alpha$ and thermal occupation $\eta=(1-\eta)N_0$. Equality follows because the
diagonal coherent-state matrix elements determine each bounded observable in the dual maps.
The measure-and-prepare formula sends a product state on $R_A A':R_B$ to a mixture of
products on $R_A:R_B B'$, hence preserves separability on these cuts by trace-norm closure.
At larger $n_e$ independent Gaussian displacement noise on Bob's output preserves this
property.

\begin{proposition}[Increase in REE per use]\label{prop:increment}
For any normal input $\rho$ on $R_A A'R_B$, with arbitrary quantum memories, write
$\omega=(\id\otimes\chan)(\rho)$. Then
\begin{equation}
 \Er(R_A:R_B B')_\omega
 \ \leq\ \Er(R_A A':R_B)_\rho+\Phi_\eta(n_e).
 \label{eq:increment}
\end{equation}
\end{proposition}
\begin{proof}
For $n_e<N_0$, let $\mathcal B_\eta$ act by the beam splitter and discard its unused output,
with identities on the memories understood. For each separable comparison state $\sigma$
before transmission, $\mathcal B_\eta(\sigma\otimes\tau_{N_0})$ is separable after
transmission. Data processing and additivity of relative entropy on product pairs give
\[
 \begin{aligned}
 &D\!\left(\mathcal B_\eta(\rho\otimes\tau_{n_e})\middle\|
          \mathcal B_\eta(\sigma\otimes\tau_{N_0})\right)\\
 &\hspace{12mm}\le D(\rho\|\sigma)+D(\tau_{n_e}\|\tau_{N_0}).
 \end{aligned}
\]
Take the infimum over $\sigma$. At or above the EB threshold one may use the actual channel
for both inputs, so the increment is at most zero.
\end{proof}
An ordinary NE channel decreases the unregularized REE by data processing. Starting from a
separable state, the final REE is therefore at most $M\Phi_\eta(n_e)$. In particular,
applying a Bell test with fidelity $f$ to the final state gives $f\ln K-h_2(f)\le
M\Phi_\eta(n_e)$, since a separable state has overlap at most $1/K$. This is
Eq.~\eqref{eq:general-weak} for thermal loss. The same conclusion holds for the acceptance of the privacy test derived in
Appendix~\ref{app:testing}. Lemma~\ref{lem:env} is stronger: it keeps the whole photon
distribution of the environments rather than its relative entropy alone.

Define the channel REE by $\Er(\mathcal L)=\sup_\psi\Er[(\id_R\otimes\mathcal
L)(\psi_{RA'})]$, and its regularization by $\Er^\infty(\mathcal
L)=\lim_{M\to\infty}\Er(\mathcal L^{\otimes M})/M$ whenever the limit exists. The reference
initially belongs to Alice and the supremum runs over normal probes without an energy
constraint. For every positive integer $M$,
\begin{equation}
 \begin{aligned}
 \Er(\mathcal L_{\eta,n_e}^{\otimes M})&=M\Phi_\eta(n_e),\\
 \Er^\infty(\chan)=\Er(\chan)&=\Phi_\eta(n_e).
 \end{aligned}
 \label{eq:channelree}
\end{equation}
Proposition~\ref{prop:increment}, applied to the transmissions one at a time, gives the
upper bound even when the inputs are entangled across uses. Equation~\eqref{eq:momentree} on
$\rho_\mu^{\otimes M}$ gives the matching lower bound in the supremum. In the EB region
every output is separable. This argument also identifies the supremal one-use REE increase,
among inputs of finite initial REE, with $\Phi_\eta(n_e)$.

\begin{theorem}[Strict nonattainment of the channel REE]\label{thm:strict}
For $0\le n_e<N_0$ and every finite $M\ge1$, the output of every normal probe of $\mathcal
L_{\eta,n_e}^{\otimes M}$ has REE strictly less than $M\Phi_\eta(n_e)$, even with an
arbitrary reference system. In particular, no finite-energy probe attains the supremum in
Eq.~\eqref{eq:channelree}.
\end{theorem}
Appendix~\ref{app:strict} proves this by examining equality in the relative-entropy
data-processing step. The proof uses the nonorthogonality of the retained outputs for a
vacuum environment and for one photon in the environment. This strictness concerns the REE
of each individual probe. The formulas above use suprema and limits.

For finite-energy probes the gap below the supremum can be bounded explicitly.
Let $\tw$ be the state obtained with the same probe as $\rho_\mu$ and the EB twin. Write
$\Er^\infty(\rho)=\inf_{m\geq1}\Er(\rho^{\otimes m})/m$, the regularized state REE. Below
the EB threshold,
\begin{equation}
 \begin{aligned}
 D_-(n_\mu\|N_0)&\le E_D^{\NE}(\rho_\mu)\le\Er^\infty(\rho_\mu)\\
 &\le\Er(\rho_\mu)\le D(\rho_\mu\|\tw)\le\Phi_\eta(n_e).
 \end{aligned}
 \label{eq:sandwich}
\end{equation}
For the second inequality, consider a block of $m$ copies and an NE distiller with Bell
fidelity $a_m$ and output rank $K_m$. Binary data processing and the separable acceptance
bound $1/K_m$ give $\Er(\rho_\mu^{\otimes m})\ge a_m\ln K_m-\ln 2$. Divide by $m$ and take
$a_m\to 1$. Subadditivity gives $\Er^\infty\le\Er$. The last two inequalities use
separability of the twin and data processing with the fixed probe. All quantities in
Eq.~\eqref{eq:sandwich} approach $\Phi_\eta(n_e)$ in the high-energy limit. The two REE
limits were previously obtained in Refs.~\cite{pirenergy,bp}.

The known fixed-energy state results sharpen the middle of the sandwich. For these probe
states, Theorem~5 of Ref.~\cite{bp} gives $D_{\rm PPT}(\rho_\mu)=\Er^\infty(\rho_\mu)$, with
the exact energy function also computed in Lemma~6 of Ref.~\cite{pirenergy}. In the noisy
regime the distiller in Eq.~(N13) of Ref.~\cite{bp} has isotropic output. For pure loss, reverse one-way hashing~\cite{devetakWinter} achieves the reverse coherent information
$h(N)-h((1-\eta)N)$ of the probe output. This coincides with the fixed-energy value in
Eq.~(N18) of Ref.~\cite{bp}. Thus the previous protocols and the NE state converse give
\begin{equation}
 E_D^{\NE}(\rho_\mu)=\Er^\infty(\rho_\mu)
 ~~ (\text{every finite }\mu\geq1).
 \label{eq:finite-state}
\end{equation}
This use of the state-code converse only needs ordinary NE on the full input block. It does
not require monotonicity of the regularized REE under an arbitrary ordinary NE map.

For $\eta=1/2$, $n_e=0.2$ and $\mu=41$, Eq.~\eqref{eq:sandwich} gives $[0.40108,0.41359]$
bits from the lower bound and the twin. The unconstrained value is $0.41997$ bits. At
$\delta=0.02$ the high-energy counting rate is $0.38943$ bits per use. In the high-energy
limit the unflagged distiller rejects, that is $Z_{M,n_e}>\lfloor M(n_e+\delta)\rfloor$, with
probabilities $0.29265$ and $2.90\times10^{-5}$ at $M=100$ and $10^4$, respectively.
In nats, the gap of the analytic lower bound from $\Phi_\eta$ at fixed
$0<n_e<N_0$ has leading term
\[
 \frac{N_0}{2\mu}\ln\frac{N_0(1+n_e)}{n_e(1+N_0)} .
\]
At $n_e=0$ it is $N_0\ln\mu/(2\mu)$.

\section{Phase-insensitive Gaussian channels}\label{sec:pi}
Thermal loss is one of the three phase-insensitive single-mode Gaussian channels. The
environment comparison covers the other two as well, and together with the distillers of
Ref.~\cite{bp} it gives their NE capacities.
\begin{itemize}
\item The thermal amplifier $\mathcal A_{\kappa,n}$ of gain $\kappa>1$ acts as
$b=\sqrt\kappa\,a'+\sqrt{\kappa-1}\,e^\dagger$ with $e$ in $\tau_n$. It is
entanglement breaking precisely when $n\geq N_\kappa:=1/(\kappa-1)$~\cite{holevo}, so the
reference is $\theta_0=\tau_{N_\kappa}$.
\item Additive Gaussian noise $\mathcal Z_\nu$ acts as
$X\mapsto\int d^2z\,q_\nu(z)D(z)XD(z)^\dagger$ with
$q_\nu(z)=(\pi\nu)^{-1}e^{-|z|^2/\nu}$. Its environment is the
classical displacement $z$. It is entanglement breaking precisely
when $\nu\geq1$~\cite{holevo}, so the reference is $q_1$.
\end{itemize}
Below the respective EB thresholds, take $0\leq n<N_\kappa$ and $0<\nu<1$. The relative
entropies between the actual and reference environments are
\begin{equation}
 \begin{aligned}
 D(\tau_n\|\tau_{N_\kappa})&=\ln\frac{\kappa^{n+1}}{\kappa-1}-h(n),\\
 D(q_\nu\|q_1)&=\nu-1-\ln\nu ,
 \end{aligned}
 \label{eq:pi-exponents}
\end{equation}
which are the PLOB bounds of the two channels~\cite{plob}.

\begin{theorem}[NE capacities of the other phase-insensitive channels]\label{thm:pi}
For the memoryless thermal amplifier and additive Gaussian noise below their EB thresholds,
$E_{\NE}$ and $\kb$ both equal the corresponding PLOB bound in Eq.~\eqref{eq:pi-exponents},
and the strong converse holds. At or above the thresholds both capacities vanish.
\end{theorem}
\begin{proof}
Lemma~\ref{lem:env} applies with the same proof. In each case the likelihood ratio
decreases with the total photon number, respectively with
$\sum_i|z_i|^2$, a sum of $M$ exponential variables of mean $\nu$
or $1$. So the Neyman--Pearson computation of Appendix~\ref{app:testing} applies, with
Eq.~\eqref{eq:testing-nb} at means $n$ and $N_\kappa$, respectively with
the corresponding Gamma laws, and the strong-converse argument there goes through
unchanged. At or above either EB threshold the fidelity is at most $1/K$.
For the thermal amplifier, the distiller of Ref.~\cite{bp} is the
threshold map of Eq.~\eqref{eq:counter} with the roles of the two output
modes exchanged (their Appendix~G). It is completely PPT preserving with
isotropic output, hence NE: it sends a separable input to a PPT isotropic
output, which is separable by Ref.~\cite{isotropic}. NE also follows
directly from Lemma~\ref{lem:floor}, since the separable set is symmetric
under exchanging Alice and Bob. To see the rate, count photons in the mode $d$ of
Eq.~\eqref{eq:modes} at $\sinh^2r=N_\kappa$. The gain then cancels exactly,
\begin{equation}
 d=\sqrt{1+N_\kappa}\,(a-a'^\dagger)-e ,
 \label{eq:amplifier-noise}
\end{equation}
and on the squeezed probe $d$ is thermal with mean $n+(1+N_\kappa)e^{-2\xi}$, which tends to
$n$ at high energy. Equation~\eqref{eq:staterate} with $d$ in place of $c$ and $N_\kappa$ in
place of $N_0$ then achieves every rate below $D(\tau_n\|\tau_{N_\kappa})$.

For additive noise, Ref.~\cite{bp} reaches
the rate by a local pure-loss attenuation at Bob, which turns
$\mathcal Z_\nu$ into a thermal-loss channel with mean environment photon
number $\eta\nu/(1-\eta)=\nu N_0$, followed by the thermal-loss distiller, and then
lets $\eta\to1$ (their Appendix~H). A local channel preserves
separability, so this protocol is NE as well.
\end{proof}
At $\nu=0$ the additive-noise channel is the identity and the unconstrained capacities are infinite.
Together with Theorem~\ref{thm:capacity}, Theorem~\ref{thm:pi} gives the NE capacities of
all three phase-insensitive single-mode Gaussian channels.

\section{Conclusions}
We have found the NE capacities of thermal loss and of the other two phase-insensitive
single-mode Gaussian channels, thermal amplification and additive Gaussian noise. We did so
with a converse that needs only an entanglement-breaking member of the environment family,
so it applies to any memoryless channel with such a member, under LOCC as well as ordinary
NE assistance. For the phase-insensitive channels it reduces to the PLOB bound.

For thermal loss the ordinary NE capacity is therefore set by how well the actual thermal
environment can be told apart from the one at the EB threshold. The earlier photon-counting
protocol supplies the achievable rate, and the comparison explains why neither adaptive NE
interleavings nor large private shields can improve on it. We also identify the optimal
finite-block fidelity and its decay rate above capacity.

The joint inverse squeezer in the distiller acts across the two laboratories. Whether
local operations and two-way classical communication can achieve the same rate at positive
thermal noise below the entanglement-breaking threshold remains open. The ordinary NE capacity gives an exact
benchmark for the two-way capacity $Q_2$ of the thermal-loss channel.
An LOCC protocol attaining $\Phi_\eta(n_e)$ would establish
$Q_2(\chan)=\Phi_\eta(n_e)$. A proof of a strict gap would have to identify a restriction
of LOCC beyond the preservation of separability, since the photon-threshold protocol
already attains $\Phi_\eta(n_e)$ under that constraint.

\smallskip

\noindent\textbf{Acknowledgments.~}Under the authors' direction, OpenAI's ChatGPT models (GPT-6, GPT-6.2, GPT-6.3 Astra) and Anthropic's Claude Opus 5.5 were used to generate and develop candidate mathematical derivations and proofs and to improve the manuscript's presentation. The authors independently verified the AI-assisted mathematical content, revised it where necessary, and take full responsibility for the accuracy and scientific content of the work.

\appendix

\section{Target tests, exact testing quantity and strong converse}
\label{app:testing}

This appendix supplies the target tests used in Lemma~\ref{lem:env}, evaluates the
finite-block bound exactly and proves the strong converse.

For thermal loss, $\theta=\tau_{n_e}$ and $\theta_0=\tau_{N_0}$ with
$0\leq n_e<N_0$. Write $P=\tau_{n_e}^{\otimes M}$ and $Q=\tau_{N_0}^{\otimes M}$
for the product baths of mean $n_e$ and $N_0$ per mode.

For a maximally entangled target of Schmidt rank $K$, take its
rank-one projector as the acceptance test $\Pi$. For a private
target with $K$ key values, let
$\Pi=V(\Psi_K\otimes I)V^\dagger$ be the privacy test of Ref.~\cite{privatebound}, with twisting
$V=\sum_{ij}|ij\rangle\langle ij|\otimes V_{ij}$ on the key
registers and shield. Either test accepts its target with probability
one and accepts every separable state with probability at most $1/K$.
For the privacy test, expand a normalized product vector as
$(\sum_i|i\rangle |x_i\rangle)\otimes
 (\sum_j|j\rangle |y_j\rangle)$. Its acceptance probability is
\begin{equation}
 \frac1K\left\|\sum_i V_{ii}^\dagger
                 (|x_i\rangle\otimes|y_i\rangle)\right\|^2
 \leq \frac1K\left(\sum_i\|x_i\|\,\|y_i\|\right)^2
 \leq \frac1K .
\end{equation}
Linearity and trace-norm continuity extend the bound to every
separable state, including states with infinite-dimensional shields.
Squared fidelity at least $1-\varepsilon$ with the target implies
test acceptance at least $1-\varepsilon$ by monotonicity of fidelity
under the binary measurement~\cite{houQi}. Lemma~\ref{lem:env} thus yields
\begin{equation}
 \ln K\leq D_H^\varepsilon(P\|Q).
 \label{eq:testing-converse}
\end{equation}

The right-hand side is computable from two classical distributions.
The baths commute, and their likelihood ratio for a Fock string
depends only on its total photon number $k$. For mean $x$ per mode
the law of $k$ is
\begin{equation}
 b_{M,x}(k)=\binom{k+M-1}{k}
            \frac{x^k}{(1+x)^{M+k}},~~ k=0,1,\ldots ,
 \label{eq:testing-nb}
\end{equation}
with $b_{M,0}(k)=\mathbf 1_{\{k=0\}}$. Write
$B_{M,x}(t)=\sum_{k=0}^t b_{M,x}(k)$ and $B_{M,x}(-1)=0$.
For $0<\varepsilon<1$, let $t$ be the least nonnegative integer
with $B_{M,n_e}(t)\geq1-\varepsilon$, and set
\begin{equation}
 w=\frac{1-\varepsilon-B_{M,n_e}(t-1)}{b_{M,n_e}(t)} .
\end{equation}
Since the likelihood ratio decreases with $k$ for $0<n_e<N_0$,
the Neyman--Pearson test accepts below $t$ and accepts at $t$ with
probability $w$. The same prescription applies for $n_e=0$, for
which $t=0$. The exact testing quantity is therefore
\begin{equation}
 \beta_{1-\varepsilon}(P,Q)
 = B_{M,N_0}(t-1)+w\,b_{M,N_0}(t).
 \label{eq:testing-exact}
\end{equation}
For $\varepsilon=0$ and $n_e>0$, full support gives
$\beta_1(P,Q)=1$. For $n_e=0$,
$\beta_{1-\varepsilon}(P,Q)=(1-\varepsilon)(1+N_0)^{-M}$.
These expressions evaluate the converse even when the inequality
in \eqref{eq:testing-converse} is strict.

For the strong converse, let $L_M$ be the log-likelihood ratio of
the $M$ independent photon counts, and let $a_M$ be the target-test
acceptance under $P$. On the support of $P$, the law of large numbers
gives $L_M/M\to\Phi_\eta(n_e)$ in probability. For every real $u$,
splitting the pulled-back test on $\{L_M>Mu\}$ and its complement
gives
\begin{equation}
 \begin{aligned}
 a_M&\leq \Pr_P\{L_M>Mu\}
       + e^{Mu}\operatorname{Tr}[\Pi\mathcal P_M(Q)]\\
 &\leq \Pr_P\{L_M>Mu\}+e^{Mu}/K .
 \end{aligned}
 \label{eq:testing-strong}
\end{equation}
Whenever $\liminf_{M\to\infty}M^{-1}\ln K_M>\Phi_\eta(n_e)$,
choose $u$ strictly between these rates. Both terms vanish, so the
target acceptance and the squared fidelity tend to zero. This proves
the strong converse for both entanglement and private-state generation.

The same bound applies to an admissible protocol with a success flag
and fixed target whenever its unconditional operation is allowed.
If its success probability is $p_M$ and its conditional target
acceptance is at least $1-\delta_M$, testing the target after
discarding the flag gives $a_M\geq p_M(1-\delta_M)$. Thus a rate
above $\Phi_\eta(n_e)$ forces this product to vanish. In particular,
conditional fidelity tending to one and success bounded away from
zero imply the same rate limit.

\section{A direct proof of the separable photon-count bound}
\label{app:floor}

Let $W=\exp[r(ab-a^\dagger b^\dagger)]$, $c=W^\dagger bW$,
$N_0=\sinh^2 r$, and $\hat N_c=\sum_{i=1}^M c_i^\dagger c_i$.
Equation~\eqref{eq:floor} also follows from the stronger
partial-transpose identity in Eq.~(C3) of Ref.~\cite{bp}. We give a proof directly on separable states.

\paragraph{Vacuum probability.}
Set $u=\cosh r$ and $z=\tanh r$. For initial occupation $m$ of
mode $b$, projecting $b$ onto the vacuum after $W$ gives a bounded
operator on mode $a$,
\begin{equation}
 {}_b\langle 0|W|m\rangle_b=u^{-1}L_m,~~
 L_m=\frac{z^m}{\sqrt{m!}}\,u^{-a^\dagger a}a^m .
 \label{eq:floor-kraus}
\end{equation}
In the disentangled form~\cite{truaxSqueezing}
\[
 W=e^{-za^\dagger b^\dagger}u^{-(a^\dagger a+b^\dagger b+1)}e^{zab},
\]
the vacuum bra removes the first exponential and selects the term of
order $m$ in the last. The $L_m$ are the Kraus operators
of pure loss with transmissivity $u^{-2}$~\cite{ivanKraus}. Explicitly,
$L_m^\dagger L_m$ is diagonal and, on $|k\rangle$,
the sum of its diagonal elements over $m$ is
\[
 \sum_{m=0}^{k}\binom{k}{m}(1-u^{-2})^m (u^{-2})^{k-m}=1 .
\]
Thus $\sum_m L_m^\dagger L_m=I$ in the strong operator topology.

Consider a normalized product vector $|\alpha\rangle|\beta\rangle$
across the two laboratories. Each factor can contain arbitrary local
ancillas and entanglement among its $M$ modes. Write
$|\beta\rangle=\sum_{\boldsymbol m}|\boldsymbol m\rangle_{b^M}
|x_{\boldsymbol m}\rangle$ with
$\sum_{\boldsymbol m}\|x_{\boldsymbol m}\|^2=1$, and put
$L_{\boldsymbol m}=\bigotimes_i L_{m_i}$, acting trivially on Alice's
ancillas. Applying Eq.~\eqref{eq:floor-kraus} to each pair, the
probability that all $c_i$ are in vacuum is
\[
 u^{-2M}\left\|\sum_{\boldsymbol m}
 (L_{\boldsymbol m}|\alpha\rangle)\otimes|x_{\boldsymbol m}\rangle
 \right\|^2.
\]
By the triangle and Cauchy--Schwarz inequalities the squared norm is
bounded by
\[
 \bigg(\sum_{\boldsymbol m}\|L_{\boldsymbol m}\alpha\|^2\bigg)
 \bigg(\sum_{\boldsymbol m}\|x_{\boldsymbol m}\|^2\bigg)=1 .
\]
The vacuum probability is therefore at most $(1+N_0)^{-M}$. The
vacuum projector is bounded, so the inequality passes by linearity
and trace-norm continuity to the closed convex hull of product
states.

Separability enters only through the fact that Alice's vector
$|\alpha\rangle$ is the same for every $\boldsymbol m$. For an entangled
vector $\sum_{\boldsymbol m}|\alpha_{\boldsymbol m}\rangle|\boldsymbol m\rangle|x_{\boldsymbol m}\rangle$
the completeness relation no longer bounds the sum, and indeed the TMSV
$W^\dagger|0,0\rangle$ has vacuum probability one.

\paragraph{Generating function.}
For $0<s<1$, put $\lambda=1-s$ and introduce a local vacuum mode
$v_i$ for each of Bob's modes. Define $r'\geq0$ by
$\sinh r'=\sqrt{\lambda}\sinh r$. A beam splitter in Bob's
laboratory gives the normalized mode
\[
 b_i'=\frac{\sqrt{\lambda}\cosh r\, b_i+
                  \sqrt{1-\lambda}\,v_i}{\cosh r'} .
\]
This preserves separability, even with the unused beam-splitter
outputs retained. The noise mode at the new gain is
\[
 c_i'=\cosh r'\, b_i'-\sinh r'\,a_i^\dagger
      =\sqrt{\lambda}\,c_i+\sqrt{1-\lambda}\,v_i .
\]
For vacuum in $v_i$ and $k$ photons in $c_i$, all $k$
photons exit the other port with probability $(1-\lambda)^k$.
Different $k$ give orthogonal states in that port, so the vacuum
effect on $c_i'$ induces $s^{c_i^\dagger c_i}$ on $c_i$. Applying the
vacuum bound at $r'$ therefore yields
\[
 \operatorname{Tr}(\sigma s^{\hat N_c})
 \le (\cosh r')^{-2M}
 = [1+(1-s)N_0]^{-M}.
\]
The vacuum bound covers $s=0$ with $0^{\hat N_c}$ the vacuum
projector, and $s=1$ gives equality. For the product vacuum of
$a^M b^M$, the transformed mode in each pair has geometric number
law of mean $N_0$, as follows from
$W|0,0\rangle=u^{-1}\sum_{k\ge0}(-z)^k|k,k\rangle$.
This product state attains the bound at every $s$.

\section{Threshold exponent and one-shot relative-entropy witness}
\label{app:witness}

Write $G_0(s)=[1+(1-s)N_0]^{-1}$ and suppose $N_0>0$.
For $0<s\le1$ let
\[
 f_x(s)=x\ln s-\ln G_0(s).
\]
If $0<x<N_0$, its maximum is attained at
$s=x(1+N_0)/[N_0(1+x)]$. For $x=0$ take $s\downarrow0$, and
for $x\ge N_0$ the maximum is zero at $s=1$. These cases give the
clamped rate function in Eq.~\eqref{eq:ratefunction}.

The threshold projector $T_t=\mathbf{1}_{\{\hat N_c\le t\}}$
satisfies $T_t\le s^{-t}s^{\hat N_c}$ for each $0<s\le1$.
Multiplying Eq.~\eqref{eq:floor} by $s^{-t}$ and taking the
infimum gives Eq.~\eqref{eq:chernoff}, including $t=0$.
For the isotropic output of Eq.~\eqref{eq:counter}, the overlap with
the maximally entangled state is $\operatorname{Tr}(\rho T_t)$.
The output is separable exactly when this overlap is at most $1/K$~\cite{terhalVollbrecht}.
Consequently the Chernoff bound selects a dimension $K$ for which
the channel preserves separability. On independent copies of a state
with finite noise mean $x<N_0$, a threshold
$t=\lfloor M(x+\delta)\rfloor$ with $0<\delta<N_0-x$ accepts with
probability tending to one by the weak law of large numbers.

For the one-shot bound, let $\rho$ be any $M$-pair state with
$\bar n_c=M^{-1}\operatorname{Tr}(\rho\hat N_c)<\infty$. Measuring
$\hat N_c$ on $\rho$ and a separable $\sigma$ gives distributions
$P,Q$ on the nonnegative integers. For $0<s\le1$ define
$Z_s=\sum_k Q(k)s^k$ and $Q_s(k)=Q(k)s^k/Z_s$. Data processing and
the nonnegativity of $D(P\|Q_s)$ give
\begin{align}
 D(\rho\|\sigma)&\ge D(P\|Q)
 \ge M\bar n_c\ln s-\ln Z_s \nonumber\\
 &\ge M f_{\bar n_c}(s).
\end{align}
The last step uses Eq.~\eqref{eq:floor}. Taking the supremum over $s$
and the infimum over $\sigma$ proves Eq.~\eqref{eq:momentree},
without any independence assumption on $\rho$. This is the
separable-state version of the tensor-product Rains witness in Eqs.~(E1)--(E3) and
(E7)--(E9) of Ref.~\cite{bp}.

For a centered two-mode state, put $q=\tanh r$. The condition
$\langle c^\dagger c\rangle<\sinh^2r$ is equivalent to
\[
 \langle b^\dagger b\rangle+q^2\langle a^\dagger a\rangle
       -2q\,\operatorname{Re}\langle ab\rangle<0 .
\]
Exchanging the modes gives the reciprocal choice of weights. After
local Gaussian preprocessing and optimization of the weight, this
is the variance criterion of Ref.~\cite{duan}. A strict
violation at equal weights persists for $q<1$ sufficiently close to
one. Hence every entangled two-mode Gaussian state gives a positive
lower bound in Eq.~\eqref{eq:staterate} for some such choice.
\section{Strict nonattainment for normal input states}
\label{app:strict}

Fix $0<\eta<1$ and $0\leq n_e<N_0=\eta/(1-\eta)$. We prove
that every normal input to any finite number $M$ of channel uses
gives an output with relative entropy of entanglement strictly below
$M\Phi_\eta(n_e)$. In particular, this holds for every finite-energy
input. For a mixed probe, enlarge Alice's reference to purify it.
Discarding the extra reference is local, so it suffices to consider
a pure probe $|\psi\rangle_{RA'^M}$.

With the probe fixed, let $\mathcal N_\psi$ be the channel from the
$M$ input environment modes to the accessible systems $RB^M$, given
by the beam splitters and the partial trace over $E'^M$.
For a Fock vector $|\mathbf j\rangle$, write
$\omega_{\mathbf j}=\mathcal N_\psi(|\mathbf j\rangle\langle\mathbf j|)$.
The actual and threshold baths have diagonal states $P,Q$
with geometric product laws $p_{\mathbf j},q_{\mathbf j}$,
respectively. The threshold channel is entanglement breaking, so
$\mathcal N_\psi(Q)$ is separable across $R:B^M$. Hence
\begin{equation}
 \begin{aligned}
 \Er(\mathcal N_\psi(P))&\leq D(\mathcal N_\psi(P)\|\mathcal N_\psi(Q))\\
 &\leq D(P\|Q)=M\Phi_\eta(n_e).
 \end{aligned}
 \label{eq:strict-chain}
\end{equation}

A probe attaining the right-hand side of Eq.~\eqref{eq:strict-chain} would force both inequalities to be equalities. Consider the second one. The threshold state $Q$ has full support and $D(P\|Q)$ is finite, including when $P$ is the vacuum. The equality condition for relative entropy in Refs.~\cite{petz,shirokov} then gives a single recovery channel $\mathcal R$ with $\mathcal R\mathcal N_\psi(P)=P$ and $\mathcal R\mathcal N_\psi(Q)=Q$. By linearity it also recovers $X_\lambda=P-\lambda Q$. Applying trace-norm contractivity to this Hermitian operator in both directions gives
\[
 \|X_\lambda\|_1
 =\|\mathcal R\mathcal N_\psi(X_\lambda)\|_1
 \leq\|\mathcal N_\psi(X_\lambda)\|_1
 \leq\|X_\lambda\|_1 .
\]
Consequently,
\begin{equation}
 \|\mathcal N_\psi(P)-\lambda\mathcal N_\psi(Q)\|_1
 =\|P-\lambda Q\|_1 ~~ (\lambda>0).
 \label{eq:strict-norm}
\end{equation}
The ratio $p_{\mathbf j}/q_{\mathbf j}$ is maximal at $\mathbf0$.
For $n_e>0$ it decreases strictly with total photon number.
For $n_e=0$ it vanishes off $\mathbf0$.
Choose $\lambda$ strictly between its vacuum and one-photon values.
The positive part of $P-\lambda Q$ is then a positive multiple of
the vacuum projector. Its negative part assigns positive weight to
every nonvacuum Fock vector. Write $X_\lambda=X_+-X_-$ for this decomposition, with $X_+X_-=0$. The channel preserves the traces of both parts. Equality in Eq.~\eqref{eq:strict-norm} therefore means that the trace norm of their output difference still equals the sum of their traces. For positive trace-class $A,B$,
$\|A-B\|_1=\operatorname{Tr}(A+B)$ holds precisely when their
supports are orthogonal. Here $\mathcal N_\psi(X_+)$ is proportional to
$\omega_{\mathbf0}$, and $\mathcal N_\psi(X_-)$ contains a strictly positive
multiple of $\omega_{\mathbf e_1}$ in its sum of positive terms, with
$\mathbf e_1=(1,0,\ldots,0)$. Equation~\eqref{eq:strict-norm} thus forces
these two accessible states to have orthogonal supports.

To rule out this orthogonality, let $|u_{\mathbf j}\rangle$ be the
joint pure output on $RB^M E'^M$ for bath input $|\mathbf j\rangle$.
Let $S_{\mathbf j}$ project onto the support of the accessible marginal $\omega_{\mathbf j}$. Its purification satisfies $(S_{\mathbf j}\otimes I)|u_{\mathbf j}\rangle=|u_{\mathbf j}\rangle$, since the probability of the complementary projector is zero. An operator on the discarded modes commutes with these support projectors. If $S_{\mathbf e_1}S_{\mathbf0}=0$, inserting both projectors therefore gives
$\langle u_{\mathbf e_1}|(I_{RB^M}\otimes Y)|u_{\mathbf0}\rangle=0$
for every bounded $Y$ on $E'^M$. Take $Y$ to be the Weyl displacement
$D(z)=\exp(za^\dagger-\bar z a)$ on the first discarded mode and
the identity elsewhere. In terms of the inputs, $e'_1=-\sqrt{1-\eta}\,a'_1+\sqrt\eta\,e_1$. The two input modes commute, so the displacement factors into one on the signal and one on the bath. Taking the corresponding input matrix elements gives
\begin{equation}
 \chi_{\psi_{A'_1}}(-\sqrt{1-\eta}\,z)
 \langle 1|D(\sqrt\eta\,z)|0\rangle ,
 \label{eq:strict-weyl}
\end{equation}
where $\chi_\rho(w)=\operatorname{Tr}[\rho D(w)]$. The Weyl displacements are strongly continuous and have norm one. Their expectation in any density operator is therefore continuous at zero, where it equals one, even for a probe with infinite mean energy.
The second equals $\sqrt\eta\,z\exp(-\eta |z|^2/2)$.
Their product is nonzero for all sufficiently small $z\neq0$.
This contradicts \eqref{eq:strict-norm} and proves strictness in
\eqref{eq:strict-chain}. The argument applies to an arbitrary
normal probe, including probes entangled across channel uses.

\end{document}